\documentclass[reprint,footinbib,amsmath,amssymb,aps,floatfix]{revtex4-2}
\usepackage[utf8]{inputenc} 
\usepackage[T1]{fontenc}    
\usepackage{newtxtext,newtxmath}
\usepackage{microtype}
\usepackage[colorlinks=true,allcolors = blue]{hyperref}
\usepackage{color}
\usepackage{graphicx}
\usepackage{mathtools}

\newcommand{\myvec}[1]{{\mathbf{#1}}} 
\newcommand{\rvec}{\myvec{r}}
\newcommand{\uvec}{\myvec{u}}
\newcommand{\fvec}{\myvec{f}}
\newcommand{\Fvec}{\myvec{F}}
\newcommand{\Uvec}{\myvec{U}}
\newcommand{\Ivec}{\myvec{I}}
\newcommand{\Rvec}{\myvec{R}}

\renewcommand{\div}{\nabla\cdot} 
\newcommand{\grad}{\nabla}

\newcommand{\dd}{{\mathrm d}}

\newcommand{\latin}[1]{\textit{#1}}
\newcommand{\ie}{i.e.}
\newcommand{\viz}{\latin{viz.}}

\newcommand{\principia}{\latin{Principia}}

\newcommand{\imacron}{\={\i}} 

\newcommand{\ansatz}{\textit{ansatz}} 

\newcommand{\Eq}[1]{Eq.~\eqref{#1}}
\newcommand{\Eqs}[1]{Eqs.~\eqref{#1}}
\newcommand{\Fig}[1]{Fig.~\ref{#1}}

\newcommand{\partfig}[2]{\hyperref[#1]{\ref*{#1}#2}}
\newcommand{\partf}[3]{{#1}~\partfig{#2}{#3}}
\newcommand{\partFig}[2]{\partf{Fig.}{#1}{#2}}

\newcommand{\hartree}{The Hartree Centre, STFC Daresbury Laboratory, Warrington WA4 4AD, United Kingdom}
\newcommand{\edinburgh}{SUPA and School of Physics and Astronomy, The University of Edinburgh, Edinburgh EH9 3FD, United Kingdom}

\begin{document}

\title{Stokes' law from a Newton-style shell theorem}

\author{Patrick B. Warren}
\email{patrick.warren@stfc.ac.uk}
\affiliation{\hartree}
\affiliation\edinburgh

\date{\today}

\begin{abstract}
The Stokes' drag on a sphere moving at constant velocity through a viscous fluid at low Reynolds number is usually obtained by solving the Stokes equations in spherical coordinates.  Using a surface element pairing argument modeled on Newton's famous shell theorem in the \principia, and by showing that the fluid inside a uniform force shell moves as a rigid body, an elementary derivation can be given that assumes only the point-force (Oseen) solution.  The proof uses only plane geometry, and a simple solid angle integration.  A slightly more elaborate construction, again modeled on Newton, can be used to obtain the exterior flow field.
\end{abstract}

\maketitle

\section{Introduction}
Stokes' law for the drag force $\Fvec=6\pi\eta a\Uvec$ on a sphere of radius $a$ moving at constant velocity $\Uvec$ through a fluid of viscosity $\eta$ at low Reynolds number is usually obtained by solving the Stokes equations in spherical coordinates~\cite{lamb_1932, *batchelor_1967, *happel_1983}.  Interestingly, it turns out that the drag force is vectorially uniformly distributed over the surface of the sphere, at an areal force density $\fvec=\Fvec/4\pi a^2$, and consequently the fluid inside such a uniform spherical force shell moves as a rigid body, with velocity $2a\fvec/3\eta$.  This striking observation is more than just a curiosity: it was used by Onsager to compute a retarding effect in his theory for the ionic conductivity of electrolytes~\cite{onsager_1926}, and by Overbeek and Bijsterbosch to re-derive the electrophoretic mobility of a charged colloid particle in the H\"uckel limit of a thick electrical double layer~\cite{overbeek_1979}.

The result strongly recalls Newton's famous shell theorem~\cite{newton_1687}, or rather the first of two (prop.~LXX of book 1 of the \principia), in which it is shown that a particle inside a uniform spherical mass shell feels no net gravitational force.  Newton's clever argument rests on the observation that two narrow opposing cones with a common apex at the particle cut the shell at a common angle in two small surface elements whose areas grow as $r^{2}$, which cancels the $1/r^2$ of the gravitational force law, and therefore the gravitational attraction of the two surface elements also cancels.  

One can wonder if a similar argument can be constructed to determine the flow field inside a uniform spherical force shell, using the point-force (Oseen) solution to the Stokes equations~\cite{kim_1991}.  But because the Oseen kernel is \emph{even} (reflection symmetry) rather than odd, the two surface elements of the pair add rather than cancel, and moreover because the kernel decays as $1/r$ rather than $1/r^{2}$, the distances do not vanish from the problem; however elementary plane geometry gives their combined weight independently of position.  As will be demonstrated below, a simple integration over a solid angle then gives the desired result.  Since this amounts to demonstrating that the fluid inside a uniform spherical force shell moves as a rigid body at a constant velocity, it also amounts to a derivation of the Stokes' drag law itself.

\section{Interior shell theorem}
\begin{figure}[b]
  \begin{center}
    \includegraphics[width=\linewidth]{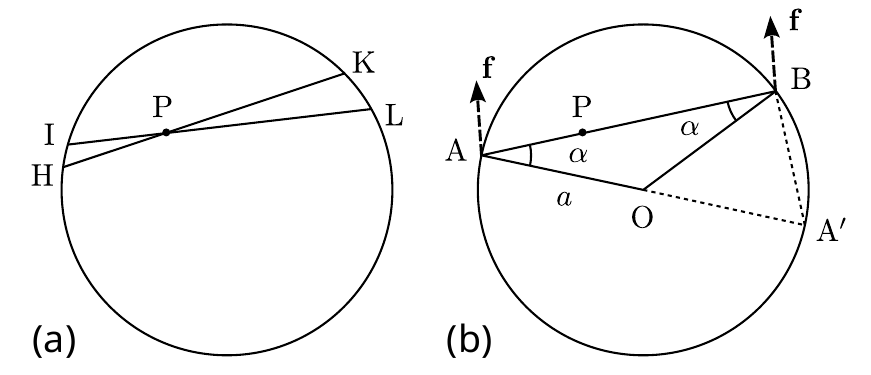}      
  \end{center}
  \caption{The interior shell problem: (a) opposing cones extended from a particle P inside a uniform spherical mass shell meet the shell at HI and KL (redrawn from Newton's \principia): as HI and KL shrink, the triangles PHI and PKL become increasingly similar\,; (b) the uniform spherical force shell problem in Stokesian dynamics: the line AOA$'$, of length $2a$, is a diameter.\label{fig:interior}}
\end{figure}

Let us start by reprising Newton's argument for the gravitational case.  \partFig{fig:interior}{a}, reproduced from the \principia, summarizes the situation.  Let a particle P be located anywhere inside a uniform spherical mass shell, and construct two narrow opposing cones as indicated.  In the limit where HI and KL become small, the cones cut the shell surface at a common angle (see \partFig{fig:interior}{b}), and the two triangles HIP and KLP become similar.  Then the areas of the surface elements IH and KL are in proportion to the square of their distances from the point P, and this proportionality is canceled by the inverse square law of gravitation, so that the gravitational forces that the two surface elements exert on the particle at P are equal and opposite.  All such surface elements on the spherical shell can be similarly paired up, and therefore one concludes, to borrow Newton's own words, ``the body [at] P will not be in any way impelled by these forces''~\footnote{Proinde corpus P nullam in partem h\imacron s attractionibus impellitur.}.

Now let us consider the uniform spherical force shell problem, illustrated in \partFig{fig:interior}{b}.  Since we are going to use integral calculus in this problem, it is simplest to employ this from the start.  First, the Oseen tensor (kernel)~\cite{kim_1991} gives the velocity at a point $\rvec$ a distance from a point force $\fvec$ as~\footnote{This can be derived for example by Fourier transforming the Stokes equations: $\eta\nabla^2\uvec-\grad p=\fvec\,\delta(\rvec)$, with $\div\uvec=0$.}.
\begin{equation}
    \uvec = \frac{\fvec+(\hat\rvec\cdot\fvec)\,\hat\rvec}{8\pi\eta r}\,.
\end{equation}
In the present problem, consider an arbitrary point P in the interior of the force shell, and consider lines such as AP in \partFig{fig:interior}{b} that emanate from P to meet the force shell.  The fluid velocity at P is then given by the integral
\begin{equation}
    \uvec=\int \frac{\fvec+(\hat\rvec\cdot\fvec)\,\hat\rvec}{8\pi\eta r}\>\frac{r^2\,\dd\Omega}{\cos\alpha}
    =\frac{1}{8\pi\eta}\int \frac{r\,\dd\Omega}{\cos\alpha}\>[\fvec+(\hat\rvec\cdot\fvec)\,\hat\rvec]\,,\label{eq:u1}
\end{equation}
where $\dd\Omega$ is the element of solid angle subtended at P, $r$ is the length of the line such as AP, $\alpha$ is the angle that the line makes with the surface normal as illustrated in \partFig{fig:interior}{b}, and the factor $1/\cos\alpha$ in the integrand is required to correct for the fact that the surface element $r^2\,\dd\Omega$ is approached obliquely.  

At this point the integral in \Eq{eq:u1} looks rather formidable since not only does $r$ vary with direction $\hat\rvec$, but so also does $\alpha$.  However, the situation is dramatically rescued by Newton's pairing trick.  Consider instead \emph{pairs} of lines emanating from P, such as PA and PB in \partFig{fig:interior}{b}, and let these have lengths $r_1$ and $r_2$ respectively.  Perforce these lines meet the shell at the \emph{same} angle, since APB is a circle chord.  With this device we can rewrite the integral in \Eq{eq:u1} as
\begin{equation}
    \uvec=\frac{1}{16\pi\eta}\int \frac{(r_1+r_2)\,\dd\Omega}{\cos\alpha}\>[\fvec+(\hat\rvec\cdot\fvec)\,\hat\rvec]\,.\label{eq:u2}
\end{equation}
But the chord AB in \partFig{fig:interior}{b} is one side of the triangle AA$'$B, which is right-angled because AOA$'$ is a diameter. Therefore 
\begin{equation}
    r_1+r_2=2a\cos\alpha\,.
\end{equation}
Substituting this into \Eq{eq:u2} gives
\begin{equation}
    \uvec=\frac{a}{8\pi\eta}\int\!\dd\Omega\>[\fvec+(\hat\rvec\cdot\fvec)\,\hat\rvec]\,.\label{eq:u3}
\end{equation}
Since the integral in \Eq{eq:u3} now no longer depends on anything except the constant force vector $\fvec$, and therefore $\uvec$ is independent of the position of P, at this point we could find $\uvec$ by placing P at the centre of the shell.  However the integral itself is relatively easy to do, most easily by exploiting dyadic notation and pulling the constant vector $\fvec$ out of the integrand, thus
\begin{equation}
\begin{split}
\uvec&=\frac{a}{8\pi\eta}\int\!\dd\Omega\>[\fvec+(\hat\rvec\cdot\fvec)\,\hat\rvec]
=\frac{a}{8\pi\eta}\int\!\dd\Omega\>[\Ivec+\hat\rvec\hat\rvec]\cdot\fvec\\[3pt]
&{}\qquad=\frac{4\pi a}{8\pi\eta}\bigl\langle[\Ivec+\hat\rvec\hat\rvec]\bigr\rangle_\Omega\cdot\fvec
=\frac{a}{2\eta}\Bigl(\Ivec+\frac{\Ivec}{3}\Bigr)\cdot\fvec
=\frac{2a\fvec}{3\eta}\,.
\end{split}\label{eq:u4}
\end{equation}
In this $\Ivec$ is the unit dyadic and $\langle\cdots\rangle_\Omega$ denotes a spherical average~\footnote{That $\langle\hat\rvec\hat\rvec\rangle_\Omega=\Ivec/3$ is most simply established by taking the trace of both sides.  A more prosaic way to arrive at the end result in \Eq{eq:u4} is to note that the only direction that features in the solid angle integral in \Eq{eq:u3} is the constant vector $\fvec$.  Taking the dot product with $\hat\fvec=\fvec/f$ therefore shows $8\pi\eta\,\uvec\cdot\hat\fvec/af = \int\dd\Omega\,[1+(\hat\rvec\cdot\hat\fvec)^2] = 2\pi\int_0^\pi\sin\theta\,\dd\theta\,(1+\cos^2\theta) = 2\pi\int_{-1}^1\dd x\,(1+x^2)=16\pi/3$, where $\theta$ is the polar angle in a spherical polar coordinate system centered on P with $\hat\fvec$ as the polar direction, and we substituted $x=\cos\theta$ in the third step.  Since $\uvec$ and $\fvec$ must be aligned, with $\uvec=(\uvec\cdot\hat\fvec)\,\hat\fvec$, this recovers $\uvec=2a\fvec/3\eta$.}.
The final result in \Eq{eq:u4} is our goal.  It demonstrates that the fluid velocity takes the same value $\uvec=2a\fvec/3\eta$ at \emph{any} interior point P, as we claimed in the introduction.  If we note that the total force $\Fvec=4\pi a^2\fvec$ then we have $\uvec=\Fvec/6\pi\eta a$ at every point in the interior.  Since this velocity also holds by continuity at the surface of the force shell itself, we have also solved the problem of determining the force on a uniformly translating sphere, which identifies $6\pi\eta a$ as the Stokes' drag coefficient.  Of course, in this derivation of the Stokes' law, the initial choice of a \emph{uniform} spherical force shell must be regarded as a particularly judicious \ansatz.

\begin{figure}
  \begin{center}
    \includegraphics[width=\linewidth]{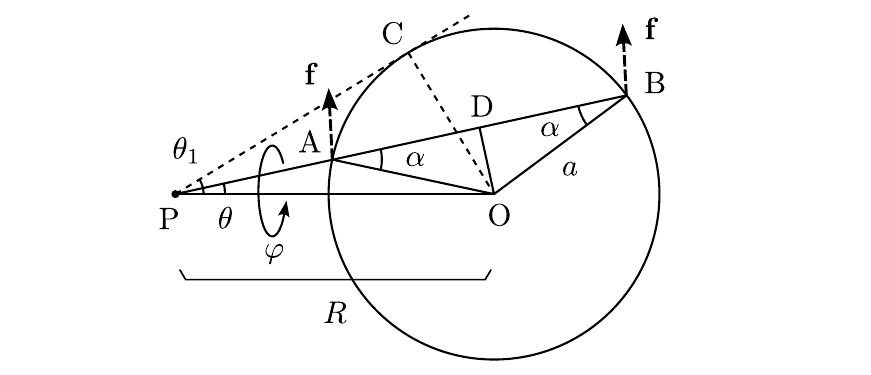}      
  \end{center}
  \caption{The exterior shell problem: the line PADB extended from exterior point P meets the shell at A and B, at angles $\alpha$ as indicated, and D is the foot of the perpendicular dropped from the center of the shell at O.  Line OP is of length $R$.  The angle $\varphi$ is the azimuthal angle in a spherical polar coordinate system $(\theta,\varphi)$ centered on P with PO as the polar axis.  The cone that the shell subtends at P has opening half-angle $\theta_1$.\label{fig:exterior}}
\end{figure}

\section{Exterior shell theorem}
The exterior case is more complex, but it is worth discussing as with a bit of effort one can obtain the entire flow field for the Stokes flow around a moving sphere.  The first point to note is that the gravitational version also becomes non-trivial.  In this context consider a particle of mass $m$ at point P outside a spherical mass shell of uniform areal mass density $\rho$, as shown in \Fig{fig:exterior}.  The surface elements are again given by $r^2\,\dd\Omega\,/\cos\alpha$, and so we conclude that the contribution to the gravitational attraction along the line PADB is given by
\begin{equation}
    \dd f = 
    \frac{Gm}{r_1^2}
    \times\frac{\rho\,r_1^2\,\dd\Omega}{\cos\alpha}
    +\frac{Gm}{r_2^2}
    \times\frac{\rho\,r_2^2\,\dd\Omega}{\cos\alpha}=\frac{2Gm\rho\,\dd\Omega}{\cos\alpha}\,.\label{eq:df}
\end{equation}

To get the total gravitational force acting on the particle, we should integrate this over the cone subtended by the sphere at the point P, with opening half-angle $\theta_1$ as shown in \Fig{fig:exterior}.  However the force acts along the line PADB, and we must include an additional factor $\cos\theta$ to project it onto the line PO since the component that acts at right angles is canceled by the corresponding surface elements on the other side of the shell.  The integral over the solid angle at P can be written in terms of a spherical polar coordinate system $(\theta,\varphi)$ centered on P, with the PO as the polar axis, so that $\dd\Omega=\sin\theta\,\dd\theta\,\dd\varphi$.  

In the gravitational problem the $\varphi$-integration is trivial and gives a factor $2\pi$, and so we get, for the net gravitational attraction towards the shell centre at O, 
\begin{equation}
    f=4\pi Gm\rho\int_0^{\theta_1}\frac{\cos\theta\sin\theta\,\dd\theta}{\cos\alpha}\,.\label{eq:bint}
\end{equation}
This integral looks rather tricky, but trigonometry again comes to the rescue.  Consider the right-angled triangles ODP and ODA in \Fig{fig:exterior}, where D is the foot of the perpendicular dropped from the center of the shell at O to the line PAB.  These triangles share a common side OD and therefore we must have
\begin{equation}
    R\sin\theta=a\sin\alpha\,.\label{eq:trans}
\end{equation}
Differentiating yields
\begin{equation}
    {R\cos\theta\,\dd\theta}=a\cos\alpha\,\dd\alpha\,.\label{eq:chov}
\end{equation}
%
Perusing the right-angled triangle OCP in \Fig{fig:exterior} also indicates that $\alpha\to\pi/2$ as $\theta\to\theta_1$.  The integral in \Eq{eq:bint} can then be done by substituting $\alpha$ for $\theta$, to obtain
\begin{equation}
\begin{split}
    f&=4\pi Gm\rho\,\frac{a}{R}\int_0^{\pi/2}\!\!\!\!\sin\theta\,\dd\alpha=4\pi Gm\rho\left(\frac{a}{R}\right)^2\!\int_0^{\pi/2}\!\!\!\!\sin\alpha\,\dd\alpha\\[3pt]
    &\qquad{}=\frac{4\pi Gm\rho a^2}{R^2}=\frac{GmM}{R^2}\,.\\[-9pt]
\end{split}
\end{equation}
In the second step we used \Eq{eq:trans} for a second time, and in the final step we set $M=4\pi a^2\rho$ for the total mass of the shell.  This recovers Newton's second shell theorem (prop.~LXXI of book 1 of the \principia), \viz\ that the gravitational attraction experienced by a particle outside a uniform spherical mass shell is as if all the mass were concentrated at the center of the shell.  Of course simpler calculus-based derivations of this famous result exist~\cite{feynman_1963, chapman_1983, *barnes_1984, *cameron_2022, *carimalo_2023, *messinger_2026}.

The gravitational problem is a warm-up exercise, as it were, for the Stokes problem, which is quite a bit more complicated.  Let us consider again a uniform spherical shell of constant areal force density $\fvec$, as illustrated in \Fig{fig:exterior}.  Similar arguments to those put forward for \Eq{eq:u1} now lead to 
\begin{equation}
    \frac{\dd\uvec}{\dd\Omega}=\frac{(r_1+r_2)\,[\fvec+(\hat\rvec\cdot\fvec)\,\hat\rvec]}{8\pi\eta\cos\alpha}
    =\frac{2R\cos\theta\>[\fvec+(\hat\rvec\cdot\fvec)\,\hat\rvec]}{8\pi\eta\cos\alpha}\,.
\end{equation}
In the second expression $r_1+r_2=2R\cos\theta$ follows because $r_1$ and $r_2$ correspond to the lengths PA and PB respectively, so that the sum is twice the length $\text{PD}=R\cos\theta$.  Accounting for the finite opening angle of the cone in \Fig{fig:exterior}, we then have for the fluid velocity at P, in terms of the spherical polar coordinate system $(\theta,\varphi)$ introduced above,
\begin{equation}
    \uvec =\frac{2R}{8\pi\eta}\int_0^{\theta_1}\frac{\cos\theta\sin\theta\,\dd\theta}{\cos\alpha} \int_0^{2\pi}\!\dd\varphi\>[\fvec+(\hat\rvec\cdot\fvec)\,\hat\rvec]\,.\label{eq:comp}
\end{equation}

At this point we have to be much more careful with the azimuthal angular integration than hitherto.  Unlike the interior case, where we could exploit the fact that there was no preferred direction, here $\theta$ is restricted to the cone shown in \Fig{fig:exterior}.  To proceed therefore, let us decompose the uniform shell force $\fvec$ into components parallel to and perpendicular to OP.  If we write $\Rvec$ for the vector directed from O to P, and $\hat\Rvec$ for the corresponding unit vector, these components are, respectively,
\begin{equation}
    \fvec_\parallel = (\hat\Rvec\cdot\fvec)\,\hat\Rvec\,,\quad \fvec_\perp=\fvec-\fvec_\parallel\,.\label{eq:perppar}
\end{equation}
To handle the $\varphi$-integration in \Eq{eq:comp}, it seems easiest at this point to resort to ``{Descartes' bulldozer}'', to borrow a memorable turn of phrase from Sir Sam Edwards~\cite{warner_2017}.  Writing the vector $\fvec$ and the unit vector $\hat\rvec$ in component forms in the $(\theta,\varphi)$ spherical polar coordinate system, one has
\begin{equation}
    \begin{split}
        \fvec&=(f_\parallel, f_\perp, 0)\,,\\
        \hat\rvec&=(\cos\theta, \sin\theta\cos\varphi, \sin\theta\sin\varphi)\,,\label{eq:bull}
    \end{split}
\end{equation}
where without loss of generality one can take $\varphi=0$ to correspond to the plane containing the vector $\fvec$ and the polar axis OP, so there is no azimuthal component in the first of \Eqs{eq:bull}.  The vector integrand in \Eq{eq:comp} then evaluates to
\begin{equation}
    \fvec+(\fvec\cdot\hat\rvec)\,\hat\rvec=
    \begin{pmatrix*}[l]
        \>f_\parallel(1+\cos^2\!\theta)+f_\perp \cos\theta\sin\theta\cos\varphi\\[3pt]
        \>f_\parallel \cos\theta\sin\theta\cos\varphi + f_\perp (1+\sin^2\!\theta\cos^2\!\varphi)\\[3pt]
        \>f_\parallel \cos\theta\sin\theta\sin\varphi + f_\perp \cos\varphi\sin\theta\sin\varphi
    \end{pmatrix*}\,.\label{eq:ffrr}
\end{equation}

\begin{figure}
  \begin{center}
    \includegraphics[width=\linewidth]{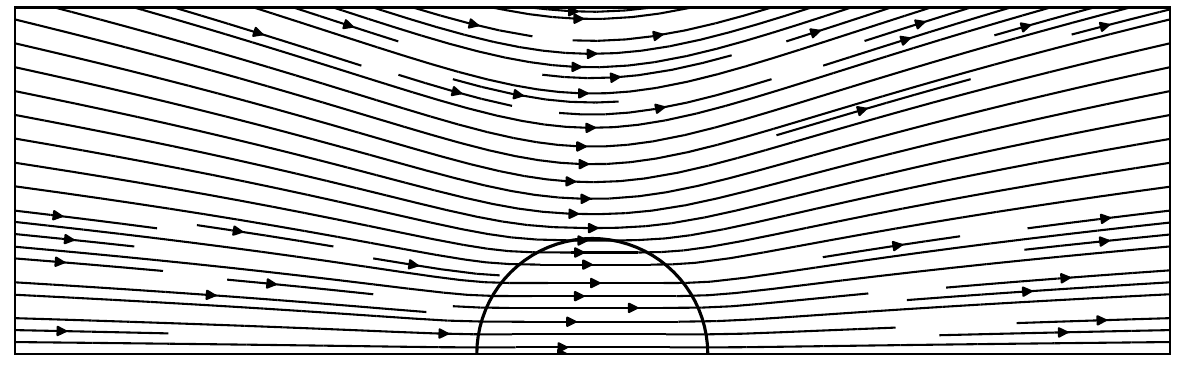}      
  \end{center}
  \caption{Stokes flow for a uniform spherical force shell (solid line).\label{fig:flowfield}}
\end{figure}

With these, the $\varphi$-integral in \Eq{eq:comp} can be done.  The third (azimuthal) component in \Eq{eq:ffrr} integrates to zero, so the intermediate result, restoring the vector notation, is 
\begin{equation}
    \int_0^{2\pi}\!\dd\varphi\>[\fvec+(\hat\rvec\cdot\fvec)\,\hat\rvec]=2\pi\fvec_\parallel(1+\cos^2\!\theta)+2\pi\fvec_\perp(1+{\textstyle\frac{1}{2}}\sin^2\!\theta)\,.
\end{equation}
The $\theta$-integral in \Eq{eq:comp} can now be handled by making the same change of variables as in the gravitational problem, using \Eqs{eq:trans} and~\eqref{eq:chov} along with $\cos^2\!\theta=1-\sin^2\!\theta$.  The result is 
\begin{equation}
\begin{split}
    \uvec =\frac{4\pi a^2}{8\pi\eta R}\int_0^{\pi/2}\!\sin\alpha\,\dd\alpha
    &\Bigr[\fvec_\parallel\Bigr(2-\Bigr(\frac{a}{R}\Bigl)^2\sin^2\!\alpha\Bigr)\\[3pt]
    &\quad{}+\fvec_\perp\Bigl(1+\frac{1}{2}\Bigr(\frac{a}{R}\Bigr)^2\sin^2\!\alpha\Bigr)\Bigr]\,.
    \end{split}
\end{equation}
These $\alpha$-integrals are now readily done, yielding
\begin{equation}
    \uvec =\frac{4\pi a^2}{8\pi\eta R}
    \Bigr[\fvec_\parallel\Bigr(2-\frac{2}{3}\Bigr(\frac{a}{R}\Bigl)^2\Bigr)
    +\fvec_\perp\Bigl(1+\frac{1}{3}\Bigr(\frac{a}{R}\Bigr)^2\Bigr)\Bigr]\,.
\end{equation}
This can be written in a more comprehendible form by substituting $\Fvec=4\pi a^2\fvec$ for the total force, and restoring the explicit vector projections using \Eq{eq:perppar}, to obtain
\begin{equation}
    \uvec =\frac{1}{8\pi\eta R}\,[\Fvec+(\hat\Rvec\cdot\Fvec)\hat\Rvec]
    +\frac{a^2}{24\pi\eta R^3}\,[\Fvec-3(\hat\Rvec\cdot\Fvec)\hat\Rvec]\,.
\end{equation}
This is our final result.  The first term can be interpreted as an Oseen tensor contribution as if all the force were concentrated at the center of the shell; this is the Stokes analogue of Newton's second shell theorem.  The second term is an additional quadrupole term required in this case~\cite{kim_1991}, with no analogue in the gravitational problem.

Making use of $\Fvec=6\pi\eta a\Uvec$, where $\Uvec$ is the translational velocity of the sphere, this result can also be written
\begin{equation}
    \uvec =\frac{3a}{4R}\,[\Uvec+(\hat\Rvec\cdot\Uvec)\hat\Rvec]
    +\frac{a^3}{4R^3}\,[\Uvec-3(\hat\Rvec\cdot\Uvec)\hat\Rvec]\,.
\end{equation}
This gives the Stokes flow field around a uniformly translating sphere.  From this one can clearly see that as $R\to a$, the flow field $\uvec\to\Uvec$ (a constant), which matches continuously with the interior solution $\uvec=\Uvec$ discussed in the preceding section.  An example of the complete flow field for a uniform spherical force shell is shown in \Fig{fig:flowfield}. 

\section{Concluding remarks}
In the above, the interior and exterior flow field generated by a uniform spherical force shell were calculated using methods inspired by Newton's shell theorems.  Of the two, the demonstration that the flow field in the interior of the shell is uniform and takes the same value at every point is perhaps the most striking, and simpler result.  As mentioned, this result was employed in the electrokinetic theories of Onsager and others~\cite{onsager_1926, overbeek_1979}, and it is pleasing to have a derivation that parallels the elegance of Newton's first shell theorem.  

The essential element of the Newtonian strategy here is to consider \emph{pairs} of surface elements that are intersected by a line through the point of interest, either on opposite sides if the point is in the interior of the shell (\partFig{fig:interior}{b}), or on the same side if the point is exterior to the shell (\Fig{fig:exterior}).  The key observation, already present in the \principia, and which follows from a basic property of circle chords, is that these two elements share a common angular weight, \ie\ the factors $1/\cos\alpha$ in \Eqs{eq:u1} or~\eqref{eq:df}.  This construction might perhaps have been more obvious in Newton's time, when Euclidean geometry and trigonometry were the \latin{lingua franca} of mathematics.  The further key simplifying feature for the Stokes problems is that it is the \emph{sum} of the two distances $r_1+r_2$ from the point of interest to the shell that enter into the calculations, and such a sum can then be simplified by elementary trigonometry.  Without this, which essentially also follows from Newton's pairing argument, the subsequent solid angle integrations would be much harder to evaluate.  

In our derivation we made extensive use of solid angle integration and elementary polar coordinate integrals, which were not available in Newton's day (or at least, not on display in the \principia).  These are a modern boon, as anyone who has tried to follow Newton's intricate logic for the second (exterior) shell theorem will undoubtedly attest.  The extension (of these purely Euclidean geometric methods) to the exterior Stokes flow problem would seem to be almost intractable, at least without modern AI methods.

\section{Declaration of AI use}
Claude Sonnet 5.5 (free version) was used to generate the initial mathematical proof, as well as an initial draft manuscript.  Both the mathematics and the manuscript have been substantially rewritten, for the present version, to clarify the logic and simplify the analysis.  Figures were drawn by hand in Inkscape, or hand coded (\Fig{fig:flowfield}) using Matplotlib.


\begin{thebibliography}{17}%
\makeatletter
\providecommand \@ifxundefined [1]{%
 \@ifx{#1\undefined}
}%
\providecommand \@ifnum [1]{%
 \ifnum #1\expandafter \@firstoftwo
 \else \expandafter \@secondoftwo
 \fi
}%
\providecommand \@ifx [1]{%
 \ifx #1\expandafter \@firstoftwo
 \else \expandafter \@secondoftwo
 \fi
}%
\providecommand \natexlab [1]{#1}%
\providecommand \enquote  [1]{``#1''}%
\providecommand \bibnamefont  [1]{#1}%
\providecommand \bibfnamefont [1]{#1}%
\providecommand \citenamefont [1]{#1}%
\providecommand \href@noop [0]{\@secondoftwo}%
\providecommand \href [0]{\begingroup \@sanitize@url \@href}%
\providecommand \@href[1]{\@@startlink{#1}\@@href}%
\providecommand \@@href[1]{\endgroup#1\@@endlink}%
\providecommand \@sanitize@url [0]{\catcode `\\12\catcode `\$12\catcode
  `\&12\catcode `\#12\catcode `\^12\catcode `\_12\catcode `\%12\relax}%
\providecommand \@@startlink[1]{}%
\providecommand \@@endlink[0]{}%
\providecommand \url  [0]{\begingroup\@sanitize@url \@url }%
\providecommand \@url [1]{\endgroup\@href {#1}{\urlprefix }}%
\providecommand \urlprefix  [0]{URL }%
\providecommand \Eprint [0]{\href }%
\providecommand \doibase [0]{https://doi.org/}%
\providecommand \selectlanguage [0]{\@gobble}%
\providecommand \bibinfo  [0]{\@secondoftwo}%
\providecommand \bibfield  [0]{\@secondoftwo}%
\providecommand \translation [1]{[#1]}%
\providecommand \BibitemOpen [0]{}%
\providecommand \bibitemStop [0]{}%
\providecommand \bibitemNoStop [0]{.\EOS\space}%
\providecommand \EOS [0]{\spacefactor3000\relax}%
\providecommand \BibitemShut  [1]{\csname bibitem#1\endcsname}%
\let\auto@bib@innerbib\@empty
\bibitem [{\citenamefont {Lamb}(1932)}]{lamb_1932}%
  \BibitemOpen
  \bibfield  {author} {\bibinfo {author} {\bibfnamefont {H.}~\bibnamefont
  {Lamb}},\ }\href@noop {} {\emph {\bibinfo {title} {Hydrodynamics}}},\
  \bibinfo {edition} {6th}\ ed.\ (\bibinfo  {publisher} {CUP},\ \bibinfo
  {address} {Cambridge, UK},\ \bibinfo {year} {1932})\BibitemShut {NoStop}%
\bibitem [{\citenamefont {Batchelor}(1967)}]{batchelor_1967}%
  \BibitemOpen
  \bibfield  {author} {\bibinfo {author} {\bibfnamefont {G.~K.}\ \bibnamefont
  {Batchelor}},\ }\href@noop {} {\emph {\bibinfo {title} {An Introduction to
  Fluid Dynamics}}}\ (\bibinfo  {publisher} {CUP},\ \bibinfo {address}
  {Cambridge, UK},\ \bibinfo {year} {1967})\BibitemShut {NoStop}%
\bibitem [{\citenamefont {Happel}\ and\ \citenamefont
  {Brenner}(1983)}]{happel_1983}%
  \BibitemOpen
  \bibfield  {author} {\bibinfo {author} {\bibfnamefont {J.}~\bibnamefont
  {Happel}}\ and\ \bibinfo {author} {\bibfnamefont {H.}~\bibnamefont
  {Brenner}},\ }\href@noop {} {\emph {\bibinfo {title} {Low Reynolds Number
  Hydrodynamics}}}\ (\bibinfo  {publisher} {Martinus Nijhoff},\ \bibinfo
  {address} {The Netherlands},\ \bibinfo {year} {1983})\BibitemShut {NoStop}%
\bibitem [{\citenamefont {Onsager}(1926)}]{onsager_1926}%
  \BibitemOpen
  \bibfield  {author} {\bibinfo {author} {\bibfnamefont {L.}~\bibnamefont
  {Onsager}},\ }\bibfield  {title} {\bibinfo {title} {Zur {T}heorie der
  {E}lektrolyte. {I}},\ }\href@noop {} {\bibfield  {journal} {\bibinfo
  {journal} {Physik. Z.}\ }\textbf {\bibinfo {volume} {27}},\ \bibinfo {pages}
  {388} (\bibinfo {year} {1926})}\BibitemShut {NoStop}%
\bibitem [{\citenamefont {Overbeek}\ and\ \citenamefont
  {Bijsterbosch}(1979)}]{overbeek_1979}%
  \BibitemOpen
  \bibfield  {author} {\bibinfo {author} {\bibfnamefont {J.~T.~G.}\
  \bibnamefont {Overbeek}}\ and\ \bibinfo {author} {\bibfnamefont {B.~H.}\
  \bibnamefont {Bijsterbosch}},\ }\bibfield  {title} {\bibinfo {title} {The
  electrical double layer and the theory of electrophoresis},\ }in\ \href@noop
  {} {\emph {\bibinfo {booktitle} {Electrokinetic Separation Methods}}},\
  \bibinfo {editor} {edited by\ \bibinfo {editor} {\bibfnamefont {P.~G.}\
  \bibnamefont {Righetti}}, \bibinfo {editor} {\bibfnamefont {C.~J.}\
  \bibnamefont {van Oss}},\ and\ \bibinfo {editor} {\bibfnamefont {J.~W.}\
  \bibnamefont {Vanderhoff}}}\ (\bibinfo  {publisher} {Elsevier/North-Holland
  Biomedical Press},\ \bibinfo {address} {The Netherlands},\ \bibinfo {year}
  {1979})\ pp.\ \bibinfo {pages} {1--32}\BibitemShut {NoStop}%
\bibitem [{\citenamefont {Newton}(1687)}]{newton_1687}%
  \BibitemOpen
  \bibfield  {author} {\bibinfo {author} {\bibfnamefont {I.}~\bibnamefont
  {Newton}},\ }\href@noop {} {\emph {\bibinfo {title} {Philosophi\ae\ Naturalis
  Principia Mathematica}}}\ (\bibinfo  {publisher} {J. Societatis Regi\ae\ ac
  Typis Streater},\ \bibinfo {address} {London},\ \bibinfo {year}
  {1687})\BibitemShut {NoStop}%
\bibitem [{\citenamefont {Kim}\ and\ \citenamefont {Karrila}(1991)}]{kim_1991}%
  \BibitemOpen
  \bibfield  {author} {\bibinfo {author} {\bibfnamefont {S.}~\bibnamefont
  {Kim}}\ and\ \bibinfo {author} {\bibfnamefont {S.~J.}\ \bibnamefont
  {Karrila}},\ }\href@noop {} {\emph {\bibinfo {title} {Microhydrodynamics:
  Principles and Selected Applications}}}\ (\bibinfo  {publisher}
  {Butterworth-Heinemann},\ \bibinfo {address} {Boston, MA},\ \bibinfo {year}
  {1991})\BibitemShut {NoStop}%
\bibitem [{Note1()}]{Note1}%
  \BibitemOpen
  \bibinfo {note} {Proinde corpus P nullam in partem h\={\i }s attractionibus
  impellitur.}\BibitemShut {Stop}%
\bibitem [{Note2()}]{Note2}%
  \BibitemOpen
  \bibinfo {note} {This can be derived for example by Fourier transforming the
  Stokes equations: $\eta \nabla ^2{\protect \mathbf {u}}-\nabla p={\protect
  \mathbf {f}}\protect \,\delta ({\protect \mathbf {r}})$, with $\nabla \cdot
  {\protect \mathbf {u}}=0$.}\BibitemShut {Stop}%
\bibitem [{Note3()}]{Note3}%
  \BibitemOpen
  \bibinfo {note} {That $\langle \protect \hat {\protect \mathbf {r}}\protect
  \hat {\protect \mathbf {r}}\rangle _\Omega ={\protect \mathbf {I}}/3$ is most
  simply established by taking the trace of both sides. A more prosaic way to
  arrive at the end result in Eq.~\protect \eqref {eq:u4} is to note that the
  only direction that features in the solid angle integral in Eq.~\protect
  \eqref {eq:u3} is the constant vector ${\protect \mathbf {f}}$. Taking the
  dot product with $\protect \hat {\protect \mathbf {f}}={\protect \mathbf
  {f}}/f$ therefore shows $8\pi \eta \protect \,{\protect \mathbf {u}}\cdot
  \protect \hat {\protect \mathbf {f}}/af = \DOTSI \intop \ilimits@ {\protect
  \mathrm d}\Omega \protect \,[1+(\protect \hat {\protect \mathbf {r}}\cdot
  \protect \hat {\protect \mathbf {f}})^2] = 2\pi \DOTSI \intop \ilimits@
  _0^\pi \sin \theta \protect \,{\protect \mathrm d}\theta \protect \,(1+\cos
  ^2\theta ) = 2\pi \DOTSI \intop \ilimits@ _{-1}^1{\protect \mathrm
  d}x\protect \,(1+x^2)=16\pi /3$, where $\theta $ is the polar angle in a
  spherical polar coordinate system centered on P with $\protect \hat {\protect
  \mathbf {f}}$ as the polar direction, and we substituted $x=\cos \theta $ in
  the third step. Since ${\protect \mathbf {u}}$ and ${\protect \mathbf {f}}$
  must be aligned, with ${\protect \mathbf {u}}=({\protect \mathbf {u}}\cdot
  \protect \hat {\protect \mathbf {f}})\protect \,\protect \hat {\protect
  \mathbf {f}}$, this recovers ${\protect \mathbf {u}}=2a{\protect \mathbf
  {f}}/3\eta $.}\BibitemShut {Stop}%
\bibitem [{\citenamefont {Feynman}\ \emph {et~al.}(1963)\citenamefont
  {Feynman}, \citenamefont {Leighton},\ and\ \citenamefont
  {Sands}}]{feynman_1963}%
  \BibitemOpen
  \bibfield  {author} {\bibinfo {author} {\bibfnamefont {R.~P.}\ \bibnamefont
  {Feynman}}, \bibinfo {author} {\bibfnamefont {R.~B.}\ \bibnamefont
  {Leighton}},\ and\ \bibinfo {author} {\bibfnamefont {M.}~\bibnamefont
  {Sands}},\ }\href@noop {} {\emph {\bibinfo {title} {The Feynman Lectures on
  Physics}}}\ (\bibinfo  {publisher} {Addison-Wesley},\ \bibinfo {address}
  {Reading, MA},\ \bibinfo {year} {1963})\BibitemShut {NoStop}%
\bibitem [{\citenamefont {Chapman}(1983)}]{chapman_1983}%
  \BibitemOpen
  \bibfield  {author} {\bibinfo {author} {\bibfnamefont {C.~J.}\ \bibnamefont
  {Chapman}},\ }\bibfield  {title} {\bibinfo {title} {A problem of unusual
  gravity},\ }\href {https://doi.org/10.2307/3617354} {\bibfield  {journal}
  {\bibinfo  {journal} {Math. Gaz.}\ }\textbf {\bibinfo {volume} {67}},\
  \bibinfo {pages} {14–17} (\bibinfo {year} {1983})}\BibitemShut {NoStop}%
\bibitem [{\citenamefont {Barnes}\ and\ \citenamefont
  {Keogh}(1984)}]{barnes_1984}%
  \BibitemOpen
  \bibfield  {author} {\bibinfo {author} {\bibfnamefont {A.}~\bibnamefont
  {Barnes}}\ and\ \bibinfo {author} {\bibfnamefont {C.~K.}\ \bibnamefont
  {Keogh}},\ }\bibfield  {title} {\bibinfo {title} {Unusual gravity},\ }\href
  {https://doi.org/10.2307/3615930} {\bibfield  {journal} {\bibinfo  {journal}
  {Math. Gaz.}\ }\textbf {\bibinfo {volume} {68}},\ \bibinfo {pages}
  {138–139} (\bibinfo {year} {1984})}\BibitemShut {NoStop}%
\bibitem [{\citenamefont {Reed}(2022)}]{cameron_2022}%
  \BibitemOpen
  \bibfield  {author} {\bibinfo {author} {\bibfnamefont {B.~C.}\ \bibnamefont
  {Reed}},\ }\bibfield  {title} {\bibinfo {title} {A note on {N}ewton's
  shell-point equivalency theorem},\ }\href {https://doi.org/10.1119/5.0072584}
  {\bibfield  {journal} {\bibinfo  {journal} {Am. J. Phys.}\ }\textbf {\bibinfo
  {volume} {90}},\ \bibinfo {pages} {394} (\bibinfo {year} {2022})}\BibitemShut
  {NoStop}%
\bibitem [{\citenamefont {Carimalo}(2023)}]{carimalo_2023}%
  \BibitemOpen
  \bibfield  {author} {\bibinfo {author} {\bibfnamefont {C.}~\bibnamefont
  {Carimalo}},\ }\bibfield  {title} {\bibinfo {title} {Comment on the article
  ``a note on {N}ewton's shell-point equivalency theorem''},\ }\href
  {https://doi.org/10.1119/5.0153897} {\bibfield  {journal} {\bibinfo
  {journal} {Am. J. Phys.}\ }\textbf {\bibinfo {volume} {91}},\ \bibinfo
  {pages} {1031} (\bibinfo {year} {2023})}\BibitemShut {NoStop}%
\bibitem [{\citenamefont {Messinger}\ \emph {et~al.}(2026)\citenamefont
  {Messinger}, \citenamefont {Rodriguez},\ and\ \citenamefont
  {Phan}}]{messinger_2026}%
  \BibitemOpen
  \bibfield  {author} {\bibinfo {author} {\bibfnamefont {P.}~\bibnamefont
  {Messinger}}, \bibinfo {author} {\bibfnamefont {S.~M.}\ \bibnamefont
  {Rodriguez}},\ and\ \bibinfo {author} {\bibfnamefont {T.~V.}\ \bibnamefont
  {Phan}},\ }\bibfield  {title} {\bibinfo {title} {A shape-preserving shell
  theorem},\ }\href {https://arxiv.org/abs/2610.11020} {\bibfield  {journal}
  {\bibinfo  {journal} {arXiv:2610.11020}\ } (\bibinfo {year}
  {2026})}\BibitemShut {NoStop}%
\bibitem [{\citenamefont {Warner}(2017)}]{warner_2017}%
  \BibitemOpen
  \bibfield  {author} {\bibinfo {author} {\bibfnamefont {M.}~\bibnamefont
  {Warner}},\ }\bibfield  {title} {\bibinfo {title} {{Sir Sam Edwards}},\
  }\href {https://doi.org/10.1098/rsbm.2016.0028} {\bibfield  {journal}
  {\bibinfo  {journal} {Biogr. Mems Fell. R. Soc.}\ }\textbf {\bibinfo {volume}
  {63}},\ \bibinfo {pages} {243} (\bibinfo {year} {2017})}\BibitemShut
  {NoStop}%
\end{thebibliography}
%

\end{document}